\documentclass[11pt]{article}

\usepackage[margin=1in]{geometry}
\usepackage{times}
\usepackage[round]{natbib}
\usepackage{booktabs}
\usepackage{graphicx}
\usepackage{epstopdf}
\usepackage{placeins}
\usepackage{subcaption}
\usepackage{amsmath, amssymb, amsfonts}
\usepackage{float}
\usepackage{xcolor}
\usepackage{url}
\usepackage[colorlinks=true, allcolors=blue]{hyperref}

\title{An Approach to Quantifying the Impact of Artificial Intelligence
on the Sciences: Perspectives from Biomedicine}

\author{%
  Francis Simpatico\thanks{Corresponding author: \texttt{franciss@symbyai.com}}
  \quad
  Ashia Livaudais \\[4pt]
  SymbyAI}
\date{}

\begin{document}
\maketitle

\begin{abstract}
Machine learning (ML) is now ubiquitous in the biomedical sciences, but prior
evidence on how well it is implemented comes almost entirely from manual
systematic reviews that do not scale beyond a few hundred papers. We present a
literature-scale audit: an LLM-based pipeline that screened $27{,}200$
open-access biomedical papers from OpenAlex --- $11{,}736$ classified as using
ML --- against failure modes drawn from the leakage taxonomy of
\citet{kapoor2023leakage}, together with a frequency-matched non-ML comparison
arm, a cross-model-family validation of both classification labels, a blind
human review of a stratified validation set, and a sandboxed execution audit
that followed every code-availability claim in the cohort to its source.
Against the human standard the classifier was $79.4\%$ accurate ($95\%$ CI
$67.7$--$89.2$), or $85.4\%$ ($74.8$--$94.3$) once review articles are recoded
under the pre-specified rule. Among assessable ML papers, $40.3\%$ report
performance metrics inadequate to the claim they support and $13.4\%$ show
evidence of illegitimate features. Of $2{,}056$ papers claiming available code,
$640$ ($31\%$) still resolve, $18$ release code matching the paper's own
methods, and exactly one builds and executes in an isolated sandbox --- and
even that one leaves its headline result unverifiable, because the released
code omits the analysis that produced it. Yet ML papers accrue $78\%$ more
citations than matched non-ML papers after adjustment (IRR $1.78$, $95\%$ CI
$1.64$--$1.94$), appear in venues with $3.5\times$ the median impact factor,
and suffer no citation penalty when their availability claims fail audit. A
forensic deep read of $200$ papers shows the automated flags mark inflated
claims (median reported improvement $16.5\%$ versus $4.3\%$, $p = .0003$)
rather than textual evidence of leakage itself. We report that as a failure
analysis of the instrument as much as a measurement of the literature: a screen
built to detect one epistemic property reliably detects a different one, and
only the execution-grounded tier separates them. The pipeline, prompts, and per-paper audit records are available from authors upon request.
\end{abstract}

\section{Introduction}

ML is now an instrument of everyday biomedical research, and the volume of
literature employing it has grown sharply over the past decade
\citep{priem2022openalex}. The enthusiasm has a well-documented dark side: ML is
easy to implement incorrectly in ways that lend weight to spurious claims ---
and traditional methods often match or outperform it \citep{vabalas2019machine}
--- through data leakage, inappropriate metrics, and a family of pitfalls
specific to biomedical data
\citep{kapoor2023leakage,lones2024avoid,whalen2022navigating}. These are not
theoretical concerns: nearly all published COVID-19 prediction models were found
at high risk of bias \citep{wynants2020prediction}, and none reviewed for
COVID-19 imaging were judged fit for deployment \citep{roberts2021common}.
Reporting frameworks such as MI-CLAIM \citep{norgeot2020miclaim} and
TRIPOD-AI/PROBAST-AI \citep{collins2021tripodai} standardize such appraisal, but
applying them requires an expert to read each paper --- which has confined every
prior assessment to a few hundred hand-curated papers. The largest prior effort
of this kind, by \citet{kapoor2023leakage}, aggregated 17 field-specific reviews
to identify 294 affected papers, then hand-analysed the 12 papers in one field
that shared complete code and data, finding errors in 4.

Large language models change the economics: they approach human-level accuracy
on literature screening and extraction \citep{khraisha2024can} at a per-paper
cost measured in cents. That makes metascience a natural application domain for
AI --- if the resulting measurements can be validated and their constructs
stated honestly. This paper attempts both.

\paragraph{Contributions.} (1) A literature-scale, fully auditable measurement
of ML implementation quality in biomedicine: $27{,}200$ open-access papers
screened directly against five failure modes from an established leakage
taxonomy --- two orders of magnitude beyond the largest prior leakage audit,
which aggregated others' reviews rather than screening papers itself --- with a
frequency-matched non-ML comparison arm that prior audits lacked. (2) A release
audit that follows every code-availability claim in the cohort through link
resolution, code--paper correspondence, environment build, and sandboxed
execution --- measuring, for the first time at this scale, what survives of a
reproducibility claim with no human rescue effort. (3) A failure analysis of the
pipeline as a scientific-AI system: both classification labels re-derived by two
independent model families on a $3{,}000$-paper subsample, validated against a
blind human review of a stratified $60$-paper sample, and a $200$-paper forensic
deep read separating what the cheap automated flags detect (inflated claims)
from what they are assumed to detect (leakage mechanisms) --- a negative result
about the instrument, established from its own released records. (4) The pipeline, versioned prompts, per-paper audit sidecars, and analysis of
record, to be released publicly (see Data and code availability).

\section{Methods}

Figure~\ref{fig:pipeline} (Appendix~\ref{app:corpus}) gives an overview. Every
work drawn into the study carries a manifest entry; every exclusion carries a
machine-readable reason code from a closed vocabulary; and every processing
stage writes a per-work JSON sidecar to persistent storage. Appendices~\ref{app:corpus}--E
give full detail for each stage; this section states the design.

\subsection{Corpus frame and enrichment sampling}

The frame is the subfield layer of the OpenAlex topic taxonomy
\citep{priem2022openalex}: all Life Sciences and Health Sciences subfields plus
Biomedical Engineering, minus 25 subfields out of scope for a biomedical audit,
leaving 81. Within that boundary we retained articles published 2010 or later
that expose an open-access PDF --- approximately 8.7 million works, and the
principal generalization limit of the study. The ML arm is drawn under an
enrichment proxy (secondary AI/CV topic assignment, or ML vocabulary in title or
abstract); the non-ML arm is drawn frequency-matched to the ML arm on
subfield~$\times$~year. The proxy is a sampling device only: every reported
analysis uses the classifier label, never the arm.

\subsection{Classification and its validation}

A confidence-gated cascade labels each paper ML / non-ML / unclear, and each ML
paper ML-primary / ML-supported, from OCR full text. The cascade buys the
necessary throughput but contains no internal independent rater, so its validity
rests on two external controls that answer different questions. A
\emph{stability} control re-classifies a random $3{,}000$-paper subsample end to
end with two model families independent of the cascade's
(Section~\ref{sec:instrument}). An \emph{accuracy} control --- a blind human
review of $60$ papers, labelled before seeing model output and stratified across
agreement and disagreement cells --- estimates accuracy against a human
standard, which is the quantity the cascade's validity ultimately rests on;
agreement between models bounds stability, not correctness. Both are reported in
Section~\ref{sec:instrument}, with full detail in Appendix~\ref{app:class}.

\subsection{Failure-mode screening}

Five checks are operationalized from the leakage taxonomy of
\citet{kapoor2023leakage}. Three are judgment checks, where a model returns the
verdict directly with a confidence rating, a verbatim supporting quotation, and
a rationale; two are extraction-plus-rule checks, where the model extracts
values only and the verdict is computed deterministically in code. Every prompt
states that absence of evidence is \texttt{UNCLEAR}, never \texttt{FAIL}.
Appendix~\ref{app:checks} gives each check and its adequacy rule.

\subsection{Release audit: from claim to sandboxed execution}

Every code-availability claim in the cohort is followed through four tiers: L0,
the claim itself; L1, the link resolves with artefacts present; L2, the released
code matches the paper's own description of its methods; L2.5, a buildable
environment specification; L3, execution in an isolated sandbox. The standard is
a no-rescue standard: reproducibility as published, with no human repair. The
L2+ readers deep-audit GitHub-hosted claims in canonical \texttt{owner/repo}
form; other hosts pass L1 unaudited, so the funnel below L1 is a floor, reported
as such.

\subsection{Forensic deep read}

A subsample of $n = 200$ ML papers --- 50 per cell of a $2 \times 2$ design over
any-flag $\times$ era (2010--2020 vs.\ 2021+) --- received a deep structured
read recording affirmative textual evidence of a specific leakage mechanism
(full-dataset preprocessing, feature selection before the split, temporal or
group leakage), whether seeds were reported, and a headline performance value
paired with its baseline. The deep read recovered a value-and-baseline pair for
121 of 200 papers ($61\%$), against $22\%$ for the shallow cohort-wide
extractor --- a $2.8\times$ per-paper yield, so extraction depth rather than the
literature limits how many papers a claim-inflation estimate can draw on. The
forensic read and the cheap checks measure different constructs, and
Section~\ref{sec:dissociation} turns on that difference.

\subsection{Statistical analysis}

The primary comparison contrasts ML with non-ML papers; the sub-comparison
contrasts ML-primary with ML-supported. Both use classifier labels, not sampling
arm; the post-classification groups are not individually matched, and
comparability rests on the shared subfield~$\times$~year frame, the year cutoff,
and regression adjustment for year and subfield, with adjusted and unadjusted
estimates reported side by side. Citations are modeled by negative binomial
regression (reported as incidence rate ratios), venue impact by Mann--Whitney
$U$ on OpenAlex's two-year mean citedness, and categorical outcomes by $\chi^2$
or Fisher's exact test; failure-mode families are corrected by
Benjamini--Hochberg FDR at $q = .05$. The furthest audit tier reached enters the
adjusted citation model as an ordinal predictor. Author count and ML-specialist
co-author were fitted as moderators. Every test emits a structured record, and
all reported numbers derive from a single frozen analysis of record
(Appendix~\ref{app:stats}).

\section{Results}

\subsection{Cohort}

The classifier assigned $11{,}736$ distinct papers to the ML group and
$15{,}423$ to non-ML, leaving 41 ($0.2\%$) \texttt{UNCLEAR}; within ML, $9{,}557$
rows are ML-primary and $2{,}479$ ML-supported. (The analysis of record computes
over $27{,}679$ classified rows, ${\sim}1.7\%$ of them duplicated manifest rows
--- since repaired; duplicated rows carry identical verdicts, so within-group
rates are unaffected; Appendix~\ref{app:limits}.) Published years span
2010--2026.

\subsection{Failure-mode prevalence within the ML corpus}

\begin{figure}[htbp]
\centering
\includegraphics[width=\textwidth]{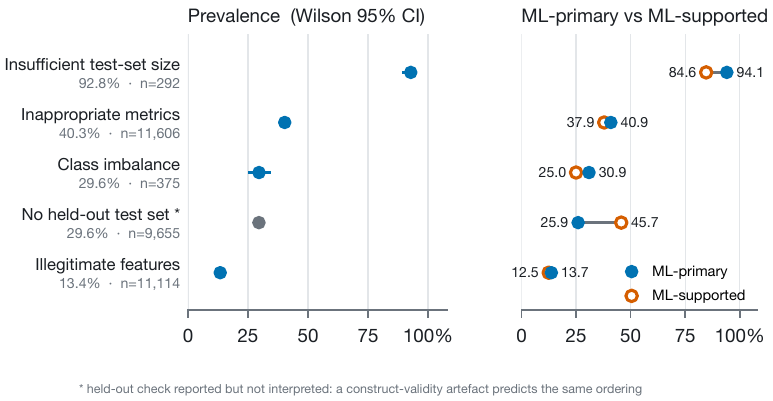}
\caption{Failure-mode prevalence within the ML corpus. Left: per-check
prevalence with Wilson $95\%$ intervals; denominators are check-specific and
differ by a factor of forty. Right: the same checks by ML subtype. Only the
held-out-test-set check separates the subtypes materially, and it is the one
check whose direction we do not interpret (see text).}
\label{fig:prevalence}
\end{figure}

Five checks are screened: no held-out test set, illegitimate features, and
inappropriate performance metrics, each returned as a direct model judgment;
class imbalance and insufficient test-set size, each computed by rule from
extracted values. Figure~\ref{fig:prevalence} reports each check as a prevalence
among ML papers with a definite verdict (Table~\ref{tab:prevalence},
Appendix~\ref{app:checks}, gives exact counts). $40.3\%$ of assessable ML
papers report performance metrics inadequate to the claim they are offered in
support of; $13.4\%$ show evidence
of features unavailable at genuine prediction time. The test-set-size rate is
extreme ($92.8\%$) but also the most selected --- a paper enters that
denominator only by reporting enough statistics to reconstruct an interval ---
so we report it without extrapolating. Failures are not concentrated in a subset
of bad papers: $42\%$ of ML papers with at least one definite verdict fail no
check and $41\%$ fail exactly one, and pairwise co-occurrence runs
$0.9$--$1.3\times$ independence, so the checks behave as near-independent
detectors of distinct problems. No composite score is constructed
(Appendix~\ref{app:stats}).

Three of five checks show no significant subtype difference after correction,
and the fourth, inappropriate metrics, is significant but negligible in size
($40.9\%$ vs.\ $37.9\%$, Cram\'er's $V = 0.03$). The centrality of the ML
contribution therefore does not meaningfully predict these failure modes --- an
interpretable null. The exception, the held-out-test-set check (ML-primary
$25.9\%$ vs.\ ML-supported $45.7\%$), is the one check on which ML-primary
papers appear better on any measure in this study, and its direction follows the
same ordering a construct-validity artefact would produce; a rigor gradient and
an applicability artefact predict the same result here, and this analysis cannot
separate them, so we report it uninterpreted (Table~\ref{tab:subtype},
Appendix~\ref{app:checks}).

\subsection{Release audit: one claim in two thousand survives}

\begin{figure}[htbp]
\centering
\includegraphics[width=\textwidth]{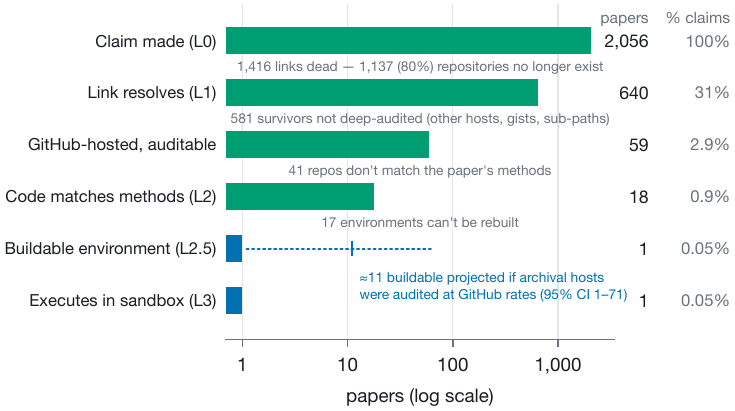}
\caption{Survival of code-availability claims across audit tiers (distinct
papers, tallied from the audit sidecars). The projected value is an
extrapolation of GitHub-observed rates over all surviving links, not a
measurement; its interval is wide because the build rate rests on one success in
eighteen.}
\label{fig:funnel}
\end{figure}

$2{,}056$ papers made a followable code-availability claim
(Figure~\ref{fig:funnel}; counts in Table~\ref{tab:funnel}). $640$ ($31.1\%$)
still resolve with artefacts present. Of the $1{,}416$ dead claims, $1{,}137$
--- $80.3\%$ of dead claims, and $55.3\%$ of every claim audited --- point at a
GitHub repository that no longer exists (or was never public). Of the 94
surviving GitHub-hosted links, the 59 in canonical \texttt{owner/repo} form were
deep-audited; 18 of those released code matching the paper's own description of
its methods; one produced a buildable environment specification; and that one
executed successfully in the sandbox (the \texttt{additivityTests} R package,
OpenAlex W2013748161).

Two readings of that figure are available and only one is supported. The
measured quantity is survival of an availability claim to unassisted execution
under a no-rescue standard --- not how often biomedical ML results replicate. On
that stricter question the count is zero, not one: the paper that executed ran
the released package's own documented example on synthetic data, and its
correspondence record states that the repository implements the paper's
statistical tests but not the simulation study that produced its headline
metric, logged \texttt{UNVERIFIABLE} rather than replicated. Applying
GitHub-observed rates to all $640$ surviving links projects on the order of 11
buildable papers cohort-wide (${\approx}\,0.5\%$ of claims) --- an order of
magnitude above the measured floor, still vanishingly small.

\begin{figure}[htbp]
\centering
\includegraphics[width=\textwidth]{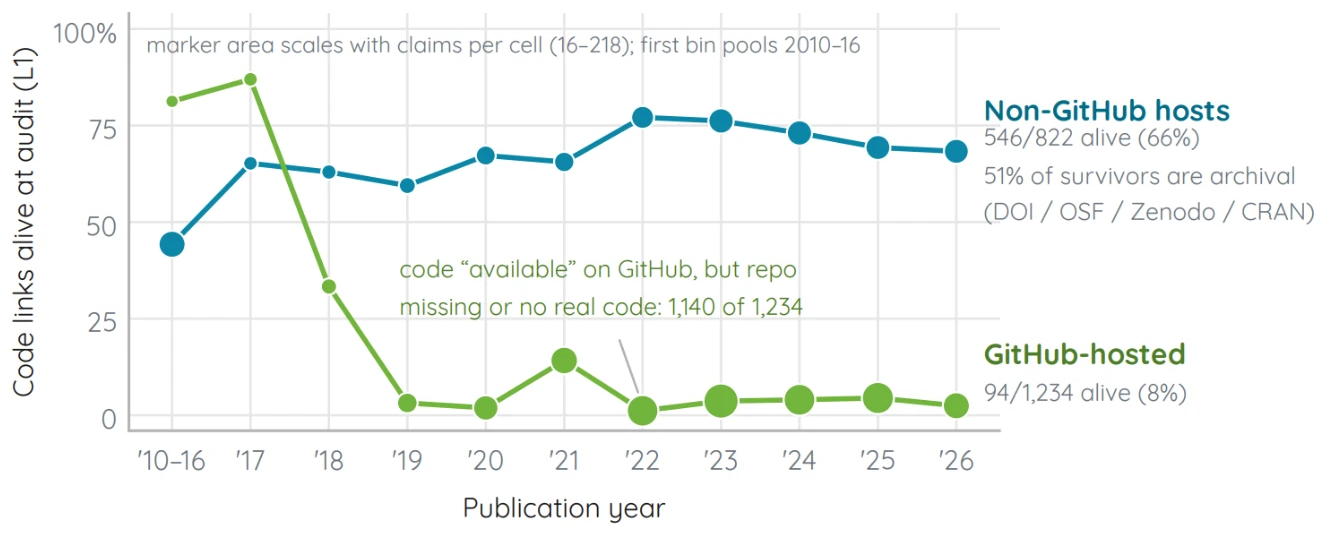}
\caption{Share of claimed-code links alive at audit, by publication year:
GitHub-hosted versus all other hosts. Marker area scales with claims per cell;
sparse early years are pooled. GitHub claims --- $60\%$ of all claims, and
concentrated after 2018 --- fail near-totally from 2019 on; half of the
surviving non-GitHub links are archival deposits.}
\label{fig:linkrot}
\end{figure}

Dead availability claims are a hosting problem. Splitting claims by host class
localizes the attrition (Figure~\ref{fig:linkrot}). GitHub-hosted claims are $60\%$ of all claims audited
($1{,}234$ of $2{,}056$) and fail at $92\%$ (94 alive); claims on all other
hosts survive at $66\%$ ($546$ of $822$). The failure mode is not gradual link
rot: GitHub claims concentrate in 2019--2026 (median year 2023) and fail
near-totally within a few years of publication --- consistent with repositories
that were deleted quickly or never made public --- while the small population of
pre-2018 GitHub claims mostly survives. Non-GitHub dead links, by contrast, do
skew older than surviving ones ($p = 4 \times 10^{-5}$), the signature of
genuinely aging lab and project pages. Archival infrastructure (DOI-resolved
Zenodo, OSF, CRAN and kin) accounts for half of all surviving non-GitHub links,
and no archival link was found dead --- though dead non-GitHub links carry no
recorded host, so archival mortality is bounded, not measured
(Appendix~\ref{app:audit}). Mandated archival deposits appear to outlive
author-hosted repositories --- an immediately actionable finding for journal
availability policy (Section~\ref{sec:discussion}).

\subsection{The attention economy does not price verifiability}

\begin{figure}[htbp]
\centering
\includegraphics[width=\textwidth]{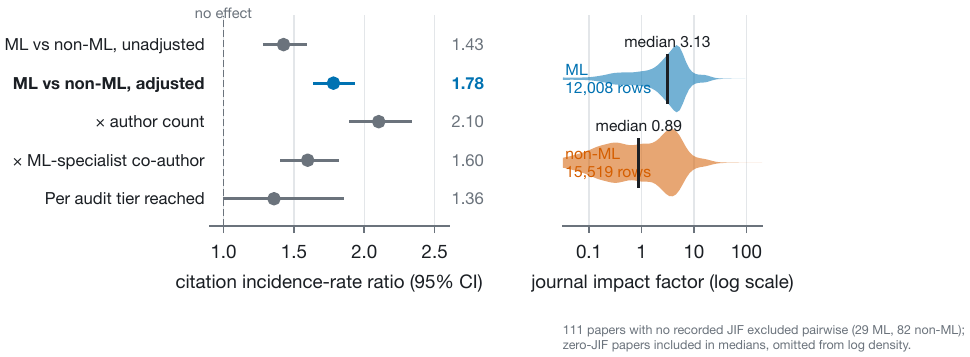}
\caption{Left: citation incidence rate ratios with $95\%$ CIs. The adjusted ML
premium exceeds the unadjusted one, so the premium is not an artefact of ML work
being more recent; the audit-tier coefficient is the only interval crossing
unity. Right: journal impact factor by group (log scale), medians marked; that
panel's $n$s are analysis-of-record rows with a recorded impact factor, so they
exceed the distinct-paper counts in Section~3.}
\label{fig:attention}
\end{figure}

ML papers are cited $78\%$ more than non-ML papers after adjustment for year and
subfield (IRR $1.78$ $[1.64, 1.94]$, $p \approx 4 \times 10^{-41}$); the
adjusted estimate exceeds the unadjusted $1.43$, so the premium is not an
artefact of ML work being more recent or better-placed
(Figure~\ref{fig:attention}). The venue gap is larger still: median journal
impact factor $3.13$ against $0.89$ (rank-biserial $r = .35$). Retraction is
rare in both groups but roughly twice as likely among ML papers ($0.23\%$ vs.\
$0.12\%$, OR $2.02$, $p = .018$), and within ML is concentrated among ML-primary
work (OR $7.02$, $p = .026$ --- 27 events against 1, a direction rather than a
magnitude). The premium persists under both fittable moderators (author-count
interaction IRR $2.10$; ML-specialist co-author IRR $1.60$, fitted on $n =
26{,}849$), so neither explains it away.

Among audited papers, the furthest audit tier reached does not predict fewer
citations: $1.36$ per tier step ($[0.995, 1.855]$, $p = .054$), a trend that if
anything runs positive. There is no evidence in this cohort that failing an
availability audit carries a citation cost --- an absence of evidence, stated as
such. One methodological result rides alongside: an interim estimate on a
partial audit snapshot ($n = 679$) was significantly inverse ($0.67$, $p =
.023$) and reversed on audit completion; mid-pipeline estimates from pipelines
of this kind should be treated as provisional by default.

\subsection{Flags mark inflated claims, not leakage evidence}
\label{sec:dissociation}

\begin{figure}[htbp]
\centering
\includegraphics[width=\textwidth]{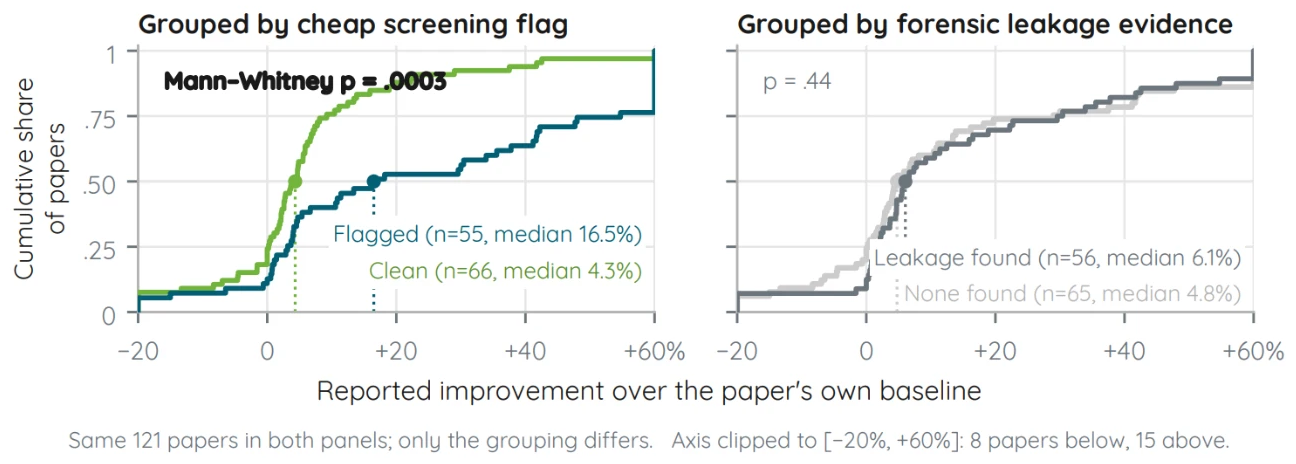}
\caption{The same 121 forensic-subsample papers in both panels; only the
grouping differs. Left: reported relative improvement grouped by cheap screening
flag. Right: the same quantity grouped by affirmative forensic leakage evidence.
The screen separates large claims from small ones; the leakage construct does
not.}
\label{fig:inflation}
\end{figure}

In the forensic subsample ($n = 200$, zero read errors), 98 papers ($49\%$)
showed affirmative textual evidence of a leakage mechanism, and 6 ($3\%$)
reported a random seed. ``Cheap'' here refers to cost, not confidence: the five
screening checks run as single-pass model calls over the paper text alone --- no
human reading, no access to code or data --- whereas the forensic read is a
structured deep read of each paper in the subsample. The central result is a
dissociation (Figure~\ref{fig:inflation}): papers the cheap checks flagged
report a median
improvement over their own baseline of $16.5\%$, against $4.3\%$ for unflagged
papers ($p = .0003$) --- yet those same flagged papers are no more likely to
show affirmative leakage evidence than unflagged ones ($52\%$ vs.\ $46\%$), and
papers with leakage evidence do not report larger improvements ($6.1\%$ vs.\
$4.8\%$, $p = .44$). The corpus-wide meta-analytic estimate through the shallow
extractor is uninformative ($n = 86$ papers with value and baseline; all $p \geq
.20$).

The cheap checks are therefore a detector of inflated claims rather than of
leakage, notwithstanding the taxonomy they are drawn from. An elevated flag rate
licenses a claim about how large reported effects are --- not about the
mechanism that produced them. Establishing the latter requires comparing
reported values against faithful reruns, which this study reaches for exactly
one paper.

\subsection{The measurement instrument is accurate and reproducible where it matters}
\label{sec:instrument}

On the $3{,}000$-paper subsample, the cascade's ML/non-ML labels reproduce
across independent model families at $\kappa = 0.81$--$0.87$ (agreement $93.5\%$
with \texttt{llama-3.3-70b}, $90.8\%$ with \texttt{gpt-4o-mini}, against
$94.0\%$ between the two independents); where the independents agree with each
other ($n = 2{,}794$), the cascade matches them $94.8\%$ of the time, a $5.2\%$
ceiling on cascade-specific stage-1 disagreement. The
ML-primary/ML-supported split reproduces far less well ($\kappa \approx 0.5$),
with one independent model placing the boundary substantially differently, and
the sub-comparison should be read with that in mind
(Table~\ref{tab:agree}, Appendix~\ref{app:class}).

Stability is not accuracy, so the cascade was also scored against a human
standard. A single rater labelled a blind sample of 60 papers drawn across three
strata (all-models-agree, cascade-dissents, models-disagree), reweighted to the
composition of the $2{,}973$-paper agreement subsample. Under the rater's
applied interpretation --- classifying by subject matter --- stratified cascade
accuracy was $79.4\%$ ($95\%$ CI $67.7$--$89.2$). Recoding the eleven ML-topic
review articles as \texttt{non\_ml}, per the pre-specified rule that discussing
machine learning does not constitute machine-learning use, gives $85.4\%$
($95\%$ CI $74.8$--$94.3$); the difference between the two figures arises solely
from those eleven papers. Per-stratum accuracy was $86.7\%$ (26/30) where all
models agreed, and $20\%$ in each of the two oversampled disagreement strata
(4/20 and 2/10). Cohen's $\kappa$ on this sample is $0.114$ and is not
interpretable as an agreement statistic, since the disagreement strata are
deliberately oversampled. The sample is small and single-rater; both readings
carry wide, substantially overlapping intervals and should not be treated as
distinguishable (Appendix~\ref{app:limits}).

Tool-concentration results --- declining Herfindahl indices as subfields mature,
no support for a tool-monoculture story --- are in Appendix~\ref{app:tools}.

\section{Discussion}
\label{sec:discussion}

\paragraph{Verifiability is not priced.} Every incentive-bearing signal in this
cohort runs the same direction: ML papers are cited more, placed in
higher-impact venues, and retracted more; papers whose availability claims fail
audit lose nothing. The reward system prices the claim of ML and, apparently,
nothing about whether it can be checked --- the quantitative shape of a market
failure manual audits have long suggested but could not measure at scale.
Interventions aimed at readers (checklists, badges) address the wrong side of
that market unless they also touch citation and venue incentives.

\paragraph{Verification infrastructure, not author virtue.} More than half of
every code-availability claim we audited points at a GitHub repository that no
longer exists --- and the failure pattern indicates repositories deleted quickly
or never made public, not links that aged out. Meanwhile archival deposits
persist, and the one claim that executed pointed at a GitHub repository for a
package also published on CRAN --- infrastructure that enforces buildability as
a condition of existence, which is plausibly why it built at all. The actionable
version of this finding is boring and cheap: journals requiring a DOI-addressed
archival deposit (Zenodo/OSF-style) at acceptance, rather than a URL, would have
preserved most of what this cohort lost --- and, because the loss occurs at or
near publication time, a check at acceptance is exactly when it would bite.

\paragraph{What an automated rigor screen measures.} Our forensic result cuts
both ways for AI-for-metascience. The flags are real signal --- they identify
papers whose claimed improvements are four times larger --- but they are not
evidence of the mechanism they are named for. Any deployment of LLM screening as
a rigor instrument should state its construct this plainly: cheap screens rank
papers by how far their claims outrun their reporting; only execution-grounded
audits convert that ranking into a measured inflation tax. Sandboxed, no-rescue
execution keyed to each paper's own headline metric --- what the L3 tier
prototypes --- is the infrastructure that would.

\paragraph{Relation to prior work.} \citeauthor{kapoor2023leakage}'s twelve
hand-analysed papers \citep{kapoor2023leakage} and our execution count should
not be compared directly: their twelve were selected for having complete code
and data, whereas ours measures survival of availability claims as published,
with no rescue --- the complementary lower bound.

\section{Limitations}

The cohort is the retrievable open-access subset ($27{,}200$ of $49{,}179$
sampled), truncated by host rate-limiting rather than design; round-robin
ordering preserves stratum balance, but results generalize only to fetchable OA
biomedical literature. All labels come from proprietary LLMs; classification is
a single-family cascade whose validity rests on the cross-family stability study
and a single-rater blind spot-check of 60 papers, and ambiguity routes to
\texttt{UNCLEAR}, never \texttt{FAIL}, so a hedged or unconventionally described
failure is more likely lost from the denominator than miscounted as a pass. The
spot-check is small enough that its two readings ($79.4\%$ and $85.4\%$) have
substantially overlapping intervals, and no human--human agreement figure is
available, so the ceiling on achievable classifier accuracy is unknown. The five
checks are one slice of the documented pitfall space, two ran on a
$1{,}700$-paper subset, and all five presuppose a predictive design with no
\texttt{NOT\_APPLICABLE} verdict available --- which is why no cross-arm failure
contrast is reported and why the held-out check's subtype difference is left
uninterpreted. The release audit reads GitHub-hosted claims only past
resolution and applies a no-rescue standard, so it is a floor; its
claim-inflation contrasts are claims-based, the true tax awaiting execution at
scale. Venue impact uses OpenAlex two-year mean citedness, not field-normalized.
Both comparisons are observational: frequency-matched and regression-adjusted,
not individually matched or randomized. Full statements in
Appendix~\ref{app:limits}.

\section{Conclusion}

ML implementation quality in biomedicine has a measurable floor, and the reward
system pays the ML premium without inspecting any of it: two in five assessable
ML papers support their claims with inadequate metrics, more than two-thirds of
code-availability claims lead nowhere, and not one paper in the cohort could be
carried to a verified replication of its own headline number. The pipeline that
measured this is cheap, auditable, and explicit about what its flags
do and do not mean --- the standard, we argue, for any AI-for-metascience
instrument.

\subsubsection*{Data and code availability}

The processed corpus --- per-work OCR text, classification, failure-mode, audit
and forensic sidecars, and every execution artefact --- and the pipeline
library, with versioned prompts, the frozen analysis of record, and 128 unit
tests, are currently held in internal storage and will be released publicly in
a subsequent version of this preprint. For now, they are available upon request.

\subsubsection*{Use of large language models}

LLMs are this study's measurement instrument, not an incidental aid: Gemini 2.5
Flash and Pro perform classification, the judgment checks, both extraction
passes, and the forensic read; GPT-4o-mini and Llama-3.3-70B are the independent
raters in the agreement study. Every prompt is versioned. LLM
assistance was also used in drafting this manuscript; all reported numbers were
recomputed from the artefacts rather than taken from generated text,
and the authors are responsible for the content.

\appendix

\section{Corpus construction and provenance}
\label{app:corpus}

\begin{figure}[htbp]
\centering
\includegraphics[width=\textwidth]{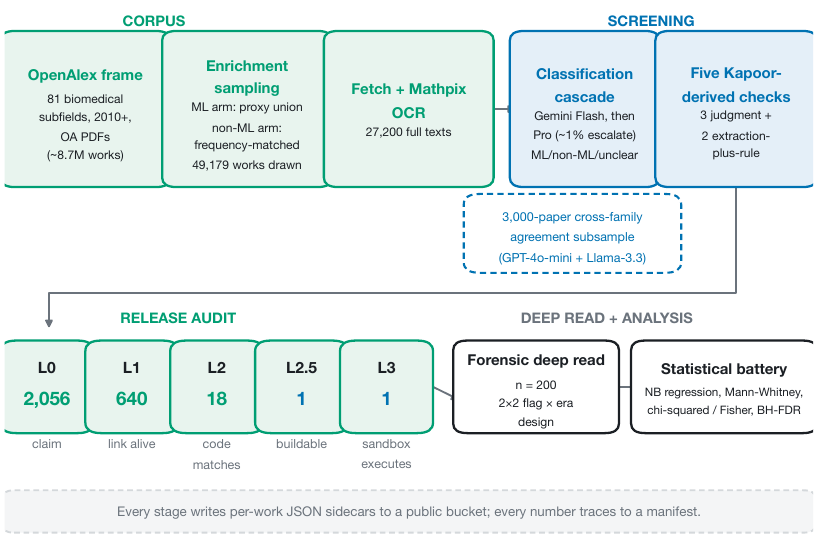}
\caption{The qml\_v1 pipeline. A stratified, ML-enriched draw from an
81-subfield OpenAlex frame is fetched, OCR'd, and classified by a
confidence-gated cascade; classified papers receive five failure-mode checks;
every code-availability claim is followed from the claim itself through four
audit tiers ending in sandboxed execution; and a 200-paper forensic deep read
provides the construct check on the automated flags.}
\label{fig:pipeline}
\end{figure}

\subsection{Frame boundary}

Selection keys on the subfield layer of the OpenAlex topic hierarchy rather than
the topic layer: topics are machine-generated clusters and unstable across
OpenAlex releases, whereas subfields are a curated taxonomy that can be stated
and defended. The frame comprises all Life Sciences and Health Sciences
subfields plus subfield 2204 (Biomedical Engineering), minus 25 subfields
dropped as out of scope for a biomedical audit --- chiefly agriculture,
veterinary science, allied health, nursing administration, dentistry, and
complementary medicine --- leaving 81. The full drop list, with a recorded
reason per subfield, will be released with the corpus design tables; the cuts removed
approximately $15\%$ of the frame's mass but only approximately $10\%$ of its ML
population. Within the boundary, works of \texttt{type:article} published 2010 or
later with an open-access PDF location (\texttt{best\_oa\_location.pdf\_url}) are
retained --- approximately $29\%$ of the boundary, on the order of 8.7 million
works. The frame snapshot (query, retrieval date, cursor order) is recorded with
the draw; retrieval and processing ran to 2026-08-28.

\subsection{Enrichment signals}

The ML-arm proxy has two signals, used for sampling only. Signal A (citation
cluster): a secondary topic in subfield 1702 (Artificial Intelligence) or 1707
(Computer Vision), catching papers embedded in the ML literature that never use
the phrase ``machine learning''. Signal B (vocabulary): ML terminology in the
title or abstract, catching ML-supported papers living entirely inside
biomedical citation neighbourhoods; OpenAlex caps a search at five boolean
operators, so longer term lists were issued as multiple queries and
de-duplicated. The signals overlap by $18$--$25\%$ (of signal B and signal A
respectively; $12\%$ by Jaccard); their union is approximately $582{,}000$ works
($\approx 2\%$ of the full subfield boundary), of which on the order of
$170$--$260{,}000$ also expose a fetchable PDF. Subfield allocation is
proportional to the subfield's ML-union count, capped at $2{,}500$ works per
subfield; the specified floor of 50 is not binding in the realised allocation,
where 27 small subfields fall below it. At least $30\%$ of the ML draw was
required to fall in 2010--2020, so that analyses requiring a complete five-year
forward citation window are not starved by post-2019 ML volume; the realised
share was $30.1\%$ in aggregate, though 41 of 81 subfields fall below $30\%$
individually. A fixed seed plus the recorded frame snapshot make the draw exactly
reproducible and allow incremental top-up without re-drawing.

\subsection{Inclusion criteria and manifest}

\begin{figure}[htbp]
\centering
\includegraphics[width=\textwidth]{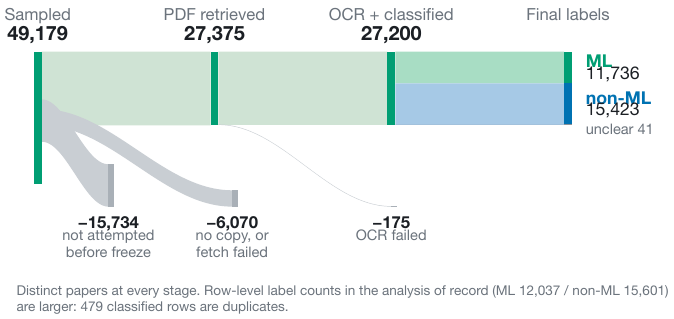}
\caption{Retention from sampling frame to classified cohort, distinct papers at
every stage.}
\label{fig:retention}
\end{figure}

Records were admitted subject to three ordered criteria, the first failure
determining a record's fate: (1) resolvable identifier (exclusions
\texttt{metadata\_incomplete}, \texttt{duplicate\_paper\_id}); (2) publication
year present and $\geq 2010$ (\texttt{missing\_publication\_year},
\texttt{publication\_year\_before\_cutoff}); (3) full-text availability
(\texttt{missing\_pdf\_url}, \texttt{pdf\_fetch\_failed}, \texttt{invalid\_file},
\texttt{extraction\_failed}). A fourth criterion used in our pilot --- requiring
a reconstructable abstract --- was deliberately dropped: it served a
title-and-abstract rater that v1 does not use (all classification runs on OCR
full text) and cost approximately $42\%$ of retrieved records for no analytic
benefit. Every record receives a manifest entry recording provenance and fate;
the first exclusion recorded is final; the manifest is reconciled after every
stage by verifying pulled $=$ included $+$ excluded; and all reported counts
derive from this manifest. Figure~\ref{fig:retention} shows retention.

\subsection{Full-text acquisition}

Full text was recovered through a two-vendor router rather than a single engine.
The Mathpix Files API is preferred --- it accepts whole PDFs in batch and
returns Markdown with \LaTeX{} mathematics preserved, which matters for the
methods sections the failure-mode checks read --- but it is reserved against a
monthly page cap; once that cap is consumed the router falls through to Datalab,
which converts per file. Over the $27{,}200$ documents in the analysed cohort
the realised split, read back from the released \texttt{.ocr.json} sidecars, is
$25{,}707$ documents ($94.5\%$; $325{,}632$ pages) through Datalab and $1{,}493$
($5.5\%$; $18{,}547$ pages) through Mathpix --- so Datalab, the fallback by
design, did the large majority of the work in practice. Transport and conversion
failures are recorded per work with their engine and reason in
\texttt{data/ocr\_failures.csv} (511 records over 379 works, most of which
succeeded on retry).

\subsection{Achieved cohort and truncation}

Tier-1 ingestion retrieved $27{,}375$ PDFs; $27{,}200$ completed OCR and
classification; 175 works lacked a usable OCR result. Ingestion was frozen when
the OpenAlex content host began hard-throttling hosted-PDF downloads; the works
remaining in the draw are predominantly hosted-only. By sampling arm the
analysed rows are $16{,}574$ ML-arm and $11{,}105$ non-ML-arm (60/40 rather than
50/50, because ML-arm works had richer hosted-PDF coverage); by classifier label
--- what every analysis uses --- the distinct-paper cohort is $11{,}736$ ML,
$15{,}423$ non-ML, and 41 unclear. The analysis of record carries $27{,}679$
classified rows including 479 duplicated rows (${\sim}1.7\%$, subsequently
repaired; the full tier-1 manifest carries 595 duplicates across all $49{,}774$
rows), duplication being roughly twice as common among ML papers; duplicated
rows carry identical verdicts, so within-group rates are unaffected while
row-level analyses slightly overstate precision. Tier 2 (extraction-only breadth
pass over the same 81-subfield frame with no ML enrichment) reached $32{,}087$
papers at freeze; Tier-1 works are a subset of Tier-2 processing, so no work is
extracted twice.

\subsection{Venue and author enrichment}

OpenAlex work payloads embed dehydrated source objects without
\texttt{summary\_stats}, so journal impact factor is unavailable as retrieved.
Distinct source identifiers were collected across retained papers and the full
Source entities fetched once per venue; the two-year mean citedness (OpenAlex's
open JIF analogue) and $h$-index were written back onto each work's recorded
source. Venues with no reported summary statistics remain unenriched and are
excluded pairwise from JIF comparisons only. An author-entity pass supplies the
ML-specialist co-author moderator.

\section{Classification and validation detail}
\label{app:class}

\subsection{Label definitions}

A paper counts as ML if it trains, fine-tunes, or evaluates a model that learns
from data; applies a pretrained model as part of its method; or proposes a new
ML algorithm or architecture. Classical statistics, rule-based systems,
deterministic simulation, and purely theoretical analysis do not count, nor does
a passing mention in related or future work, nor a survey about ML in which the
authors run no model. Stage 2 assigns \texttt{ML\_PRIMARY} (ML is the main
contribution or object of study) versus \texttt{ML\_SUPPORTED} (ML is an
instrument serving a non-ML contribution). Papers typed \texttt{NON\_ML} receive
their subtype deterministically and never reach stage 2; a subgroup audit
reports any violation. Papers \texttt{UNCLEAR} at stage 1 are excluded from all
group comparisons; papers \texttt{UNCLEAR} at stage 2 remain in the primary
comparison but are excluded from the subtype sub-comparison. Escalation
Flash$\rightarrow$Pro ran at ${\sim}1.8\%$ of papers at stage 1 and
${\sim}1.2\%$ at stage 2 ($2.3\%$ at either stage; $4\%$ in pilot);
\texttt{UNCLEAR} finals were 41 papers ($0.2\%$). Every prompt is a versioned
YAML configuration which will be released with the library.

\subsection{Cross-family agreement study}

A random subsample of $3{,}000$ papers was re-classified end to end --- both
stages, same versioned prompts, same $40{,}000$-character text prefix --- by
\texttt{gpt-4o-mini} (OpenAI) and \texttt{llama-3.3-70b-instruct} (Meta),
neither sharing a model family with the cascade. Unparseable responses were rare
and carried through as such: 21 papers ($0.7\%$) for \texttt{llama-3.3-70b}, 7
($0.2\%$) for \texttt{gpt-4o-mini}.

At stage 1 the cascade is not an outlier among the three raters (its agreement
with each independent family matches their $94.0\%$ agreement with each other)
and is not biased toward either label (ML share $41.9\%$, between
\texttt{llama}'s $39.5\%$ and \texttt{gpt-4o-mini}'s $44.5\%$). On the $2{,}794$
papers where both independents agree, the cascade matches them $94.8\%$ of the
time ($95\%$ CI $94.0$--$95.6$), dissenting 144 times; that $5.2\%$ is the
tightest bound this design places on cascade-specific stage-1 error. Stage 2 is
markedly less reproducible: part is $\kappa$'s conservatism when a category
(ML-supported) is rare, but part is genuine boundary disagreement ---
\texttt{llama-3.3-70b} assigns ML-supported to $29.5\%$ of papers against the
cascade's $13.6\%$ and \texttt{gpt-4o-mini}'s $12.8\%$, almost entirely
one-directional (183 moved primary$\rightarrow$supported, 9 the reverse). Where
the two independents agree ($n = 892$), the cascade matches them $94.3\%$ of the
time. The practical consequence: the ML/non-ML split every result rests on
reproduces at $\kappa \approx 0.87$; the primary/supported split only the
sub-comparison rests on reproduces at $\kappa \approx 0.5$.

\begin{table}[htbp]
\centering
\caption{Pairwise agreement on the $3{,}000$-paper subsample. Stage 1 is
ML/non-ML/unclear ($n = 2{,}973$ after unparseables); stage 2 is ML-primary vs.\
ML-supported among papers the cascade assigned a definite subtype ($n =
1{,}099$). $\kappa$ interpretation per \citet{landis1977measurement}.}
\label{tab:agree}
\begin{tabular}{llrl}
\toprule
\textbf{Stage} & \textbf{Rater pair} & \textbf{Agreement} & \textbf{Cohen's $\kappa$ \citep{cohen1960kappa}} \\
\midrule
1 & cascade vs.\ \texttt{llama-3.3-70b}      & $93.5\%$ & $0.865$ (almost perfect) \\
1 & cascade vs.\ \texttt{gpt-4o-mini}        & $90.8\%$ & $0.813$ (almost perfect) \\
1 & \texttt{llama} vs.\ \texttt{gpt-4o-mini} & $94.0\%$ & $0.877$ (almost perfect) \\
\addlinespace
2 & cascade vs.\ \texttt{llama-3.3-70b}      & $82.5\%$ & $0.502$ (moderate) \\
2 & cascade vs.\ \texttt{gpt-4o-mini}        & $89.4\%$ & $0.537$ (moderate) \\
2 & \texttt{llama} vs.\ \texttt{gpt-4o-mini} & $81.2\%$ & $0.458$ (moderate) \\
\bottomrule
\end{tabular}
\end{table}

\subsection{Human blind spot-check}

A single rater labelled a blind sample of 60 papers for type and subtype ---
label first, compare second --- drawn across three strata (all-models-agree,
cascade-dissents, models-disagree) and reweighted to the composition of the
$2{,}973$-paper agreement subsample. This estimates accuracy against a human
standard, the quantity the cascade's validity ultimately rests on: agreement
between models bounds stability, not correctness, since models can agree and all
be wrong.

Under the rater's applied interpretation --- classifying by subject matter ---
stratified cascade accuracy was $79.4\%$ ($95\%$ CI $67.7$--$89.2$). Recoding
the eleven ML-topic review articles as \texttt{non\_ml}, per the pre-specified
rule that discussing machine learning does not constitute machine-learning use,
gives $85.4\%$ ($95\%$ CI $74.8$--$94.3$); the difference between the two
figures arises solely from those eleven papers. Per-stratum accuracy was
$86.7\%$ (26/30) where all models agreed, and $20\%$ in each of the two
oversampled disagreement strata (4/20 and 2/10). Cohen's $\kappa$ on this sample
is $0.114$ and is not interpretable as an agreement statistic, since the
disagreement strata are deliberately oversampled. The sheet, the key, and the
scoring script will be released with the corpus.

Informal review of model outputs with evidence visible was conducted during
development as a sanity pass and is reported as such; a rater who can see the
model's answer is not blind to it.

\section{Failure-mode checks and adequacy rules}
\label{app:checks}

\subsection{Judgment checks}

For three failure modes a language model returns the verdict directly with a
confidence rating, a verbatim supporting quotation, and a brief rationale; each
prompt states that absence of evidence is \texttt{UNCLEAR}, not \texttt{FAIL},
and that verdicts must not be inferred from venue reputation. \emph{No held-out
test set} (\texttt{kapoor\_L1.1}): whether reported performance is measured on
data excluded from both training and tuning; $k$-fold cross-validation counts
only if no tuning or feature selection preceded it on the full dataset, else
\texttt{UNCLEAR}. \emph{Illegitimate features} (\texttt{kapoor\_L2}): whether any
input feature proxies for or derives from the outcome label --- information
unavailable at genuine prediction time. \emph{Inappropriate performance metrics}
(\texttt{kapoor\_bad\_metrics}): whether reported metrics can conceal weak
performance or fail to support the actual claim, with task-family scaffolding
(accuracy alone under imbalance; discrimination alone for a probability claim
with no calibration measure \citep{brier1950verification}; correlation for an
agreement claim where Bland--Altman or a concordance coefficient is indicated
\citep{blandaltman1986}; single-operating-point metrics for a general
discrimination claim; unnormalised regression error; overlap-only segmentation
metrics where the claim depends on boundaries; classification metrics on
censored time-to-event data; detection mAP without its IoU threshold).

\subsection{Extraction-plus-rule checks}

For the remaining two failure modes the model extracts only and never judges
adequacy; the verdict is computed deterministically in code. \emph{Class
imbalance}: the model reports the target's class distribution exactly as stated
(empty for continuous targets); a paper is flagged when the smallest class is
under $10\%$. \emph{Insufficient test-set size}: the model extracts metrics,
test-set sizes, per-class breakdowns, comparators, dispersion statistics, and
claim type, each with a verbatim snippet; values absent from the text return
\texttt{NOT\_REPORTED}, kept distinct from a missing answer, and estimation is
forbidden. Both ran over a $1{,}700$-paper subset; applicability gating leaves
analysable denominators of 436 (test-set size) and 819 (class imbalance) across
both arms, and 292 and 375 respectively within the ML corpus, which is what
Table~\ref{tab:prevalence} reports. The deterministic logic is covered by 66 of
the library's 128 unit tests.

\subsection{Dual extraction and conservative reconciliation}

Every extraction ran twice (\texttt{gemini-2.5-flash} and
\texttt{gemini-2.5-pro}) and was reconciled before any rule was applied --- a
stability check, not independent replication, and stated as such. Numeric values
within relative tolerance $0.02$ are averaged; values outside tolerance take the
more conservative reading (smaller sample sizes; larger dispersions);
categorical disagreements route to \texttt{UNCLEAR} with a flag; a confidence
interval is credited only if both passes report one; repeated metric names
retain the entry hardest to beat. Transport failure after five retries is
recorded as \texttt{API\_FAIL}, distinct from extraction failure, so
infrastructure problems are never degraded into substantive \texttt{UNCLEAR}
verdicts.

\subsection{Test-set adequacy}

Adequacy is assessed against the paper's own claim using intervals reconstructed
from reported statistics ($z = 1.96$); reported intervals are used when present,
and a paper whose reported quantities cannot bind an interval is recorded
not-assessable rather than assigned a verdict. Proportion metrics use the Wilson
score interval \citep{wilson1927probable}; AUROC uses the Hanley--McNeil variance
\citep{hanley1982meaning}, assigning the smaller class count to the positive
class where unidentified (slightly conservative); multiclass problems bind the
binomial on the smallest class; otherwise a normal interval from the standard
error of the estimate (never from the outcome standard deviation, which would
yield an authoritative-looking but incorrect interval). The rule then branches on
claim type: standalone precision (interval width $\leq 0.10$ at stringency
$1.0$), superiority (interval separation in the claim's direction, inverted for
lower-is-better), non-inferiority/equivalence (interval within the paper's own
stated margin; a margin-less claim is unassessable). The paper-level verdict is
the worst case across reported metrics.

\subsection{Prevalence and subtype tables}

\begin{table}[htbp]
\centering
\caption{Failure-mode prevalence within the ML corpus. $n$ = ML papers receiving
a definite verdict on that check (analysis-of-record rows).}
\label{tab:prevalence}
\begin{tabular}{lrrr}
\toprule
\textbf{Check} & \textbf{$n$} & \textbf{Failures} & \textbf{Rate} \\
\midrule
Inappropriate performance metrics & $11{,}606$ & $4{,}678$ & $40.3\%$ \\
No held-out test set              & $9{,}655$  & $2{,}854$ & $29.6\%$ \\
Illegitimate features             & $11{,}114$ & $1{,}493$ & $13.4\%$ \\
Class imbalance                   & $375$      & $111$     & $29.6\%$ \\
Insufficient test-set size        & $292$      & $271$     & $92.8\%$ \\
\bottomrule
\end{tabular}
\end{table}

\begin{table}[htbp]
\centering
\caption{Failure-mode rates by ML subtype. $p_{\mathrm{adj}}$ is
Benjamini--Hochberg corrected across the five checks.}
\label{tab:subtype}
\begin{tabular}{lrrrr}
\toprule
\textbf{Check} & \textbf{ML-primary} & \textbf{ML-supported} & \textbf{OR} & \textbf{$p_{\mathrm{adj}}$} \\
\midrule
Inappropriate performance metrics & $40.9\%$ & $37.9\%$ & $1.14$ & $0.018$ \\
No held-out test set              & $25.9\%$ & $45.7\%$ & $0.42$ & $4.0 \times 10^{-60}$ \\
Illegitimate features             & $13.7\%$ & $12.5\%$ & $1.11$ & $0.16$ \\
Class imbalance                   & $30.9\%$ & $25.0\%$ & $1.34$ & $0.29$ \\
Insufficient test-set size        & $94.1\%$ & $84.6\%$ & $2.88$ & $0.075$ \\
\bottomrule
\end{tabular}
\end{table}

\section{Release audit detail}
\label{app:audit}

\subsection{Sandboxed execution}

L3 executes each buildable specification as an isolated batch job, one container
per repository, in two phases: phase one has network access to clone the
repository, install dependencies, and fetch data onto a shared volume; phase two
runs the entry command with networking disabled, so untrusted third-party code
never has egress. Jobs carry hard timeouts (${\sim}4$h CPU, ${\sim}8$h GPU);
stdout, stderr, and artefacts are archived keyed by paper identifier. Where
runtime permits, three seeds are run and the median taken; single-seed runs are
noted per record.

\subsection{Replication tolerance and outcome taxonomy}

The tolerance band and outcome taxonomy were frozen before the first execution
batch. One run reproduces the paper's headline metric --- the number its
abstract leads with, as extracted at Tier 2 --- and receives exactly one ordinal
code (Table~\ref{tab:outcomes}). Tolerances are metric-family specific:
$\pm 0.02$ absolute for bounded $[0, 1]$ discrimination and agreement metrics;
$\pm 0.05$ absolute for correlation-type metrics; $\pm 5\%$ relative for
scale-dependent error metrics and anything else (flagged for review). Where a
paper reports an interval or seed variance wider than our band, the paper's band
governs: we do not hold a paper to a stricter standard than it holds itself. The
$\pm 0.02$ choice approximates combined seed and hardware nondeterminism for
typical biomedical ML models, deliberately generous so that estimated claim
inflation measures inflated claims rather than nondeterminism. Every execution
record stores reported and reproduced values, seeds, metric family, tolerance,
outcome code, and an environment-specification hash.

\begin{table}[htbp]
\centering
\caption{Execution outcome taxonomy. ``Replicated'' means R0 or R1; R2 is
reported separately; RX is excluded from claim-inflation estimates but retained
in the funnel, never silently folded into either side.}
\label{tab:outcomes}
\begin{tabular}{lll}
\toprule
\textbf{Code} & \textbf{Name} & \textbf{Criterion} \\
\midrule
R0 & Exact                    & Within $\pm 0.005$ of reported, or bit-exact if deterministic \\
R1 & Replicated               & Within metric-specific tolerance, same direction \\
R2 & Qualitatively replicated & Outside tolerance, central comparative claim holds \\
R3 & Not replicated           & Central claim fails, or degradation $> 2\times$ tolerance \\
RX & Indeterminate            & Metric not comparable (data drift, different split, ambiguity) \\
\bottomrule
\end{tabular}
\end{table}

\subsection{Host attribution}

Audit sidecars record the resolved URL only for links that resolved (643: 640
passing L1 plus 3 resolving to no real code), so host class for dead links is
recovered from the reason code: \texttt{REPO\_NOT\_FOUND} ($1{,}137$ claims) and
\texttt{NO\_REAL\_CODE} (3) are returned by the GitHub API and therefore
attribute the claim to GitHub, while \texttt{LINK\_DEAD} marks a non-GitHub URL
whose host was not recorded. This yields $1{,}234$ GitHub-hosted claims (94
alive, $7.6\%$) and 822 non-GitHub claims (546 alive, $66.4\%$). Among surviving
non-GitHub links, archival hosts (\texttt{doi.org}, Zenodo, OSF, CRAN,
Bioconductor, Figshare, Dryad) account for 281 ($51.5\%$); no archival link was
found dead, but because dead non-GitHub links carry no host, archival mortality
is bounded above only weakly and is not reported as zero. Of the 94 surviving
GitHub links, 59 are in the canonical \texttt{owner/repo} form the L2 reader
parses; the remaining 35 (gists, sub-paths, and other URL shapes) pass L1
unaudited along with all non-GitHub survivors. The L3 execution outcome is
recorded in the execution artefacts archived by the batch runner, keyed by paper
identifier, rather than in the audit sidecar itself.

\subsection{Funnel table}

\begin{table}[htbp]
\centering
\caption{Availability-claim survival, distinct papers, tallied from the released
audit sidecars. The analysis-of-record row table carries $2{,}093$ rows, 37 of
which are duplicates; ordinal-tier regression estimates were computed on those
rows.}
\label{tab:funnel}
\begin{tabular}{lrr}
\toprule
\textbf{Tier} & \textbf{Papers} & \textbf{Share of claims} \\
\midrule
Claim made (L0)                       & $2{,}056$ & $100\%$  \\
Link resolves, artefacts present (L1) & $640$     & $31.1\%$ \\
GitHub-hosted, auditable (L1$+$)      & $59$      & $2.9\%$  \\
Code matches the paper's claims (L2)  & $18$      & $0.9\%$  \\
Buildable environment spec (L2.5)     & $1$       & $0.05\%$ \\
Executes in sandbox (L3)              & $1$       & $0.05\%$ \\
\bottomrule
\end{tabular}
\end{table}

\section{Statistical analysis detail}
\label{app:stats}

\subsection{Tests and reporting}

Citation counts: negative binomial regression, group of interest plus
publication year and subfield covariates, unadjusted and adjusted IRRs with
$95\%$ CIs and the fitted dispersion. JIF: Mann--Whitney $U$
\citep{mann1947test} with rank-biserial correlation \citep{kerby2014simple},
medians and per-group $n$. Categorical outcomes: $\chi^2$ or Fisher's exact (any
expected cell $< 5$), odds ratios with Cram\'er's $V$ under one consistent table
orientation. Failure-mode families: Benjamini--Hochberg
\citep{benjamini1995controlling} at $q = .05$ within comparison, across the five
checks, primary and sub-comparison corrected separately; unrunnable tests are
excluded from the correction family. Statistical computing: SciPy
\citep{virtanen2020scipy}, statsmodels \citep{seabold2010statsmodels}, pandas
\citep{mckinney2010data}, NumPy \citep{harris2020array}.

\subsection{Why no composite score}

Rates are reported per failure type with exact binomial intervals and
check-specific denominators. The decision was made in advance on interpretive
grounds and the data support it empirically: pairwise co-occurrence between
checks runs $0.9$--$1.3\times$ independence, so a composite would average five
distinct constructs rather than aggregate five views of one. A composite is also
incomparable across groups in principle because exposure is unequal: papers with
more applicable checks have more opportunities to fail.

\subsection{Moderators}

Author count and ML-specialist co-author were fitted as interaction terms within
the adjusted models (the latter fitted on $n = 26{,}849$, the rows carrying a
resolved specialist flag); the premium persists in both (IRR $2.10$ $[1.89,
2.34]$ and $1.60$ $[1.40, 1.82]$); note the interaction models are fitted at
their own reference levels and on different $n$, so neither is a like-for-like
strengthening of the $1.78$ main estimate. The third pre-specified moderator ---
citation of key methodological references --- requires a reference-list
enrichment pass that was not performed and is reported as unevaluated rather
than as a null result (Appendix~\ref{app:limits}).

\subsection{Audit-tier estimate and the snapshot reversal}

The furthest audit tier reached enters the adjusted negative binomial model as
an ordinal predictor; the executed stratum is far too small for a binary
replicated-versus-not contrast. The complete-audit estimate is IRR $1.36$ per
tier step ($[0.995, 1.855]$, $p = .054$). An interim estimate on a partial
snapshot ($n = 679$) was significantly inverse ($0.67$, $p = .023$) and reversed
on completion; all audit-linked estimates are therefore reported only from the
complete set.

\section{Tool concentration}
\label{app:tools}

\begin{figure}[htbp]
\centering
\includegraphics[width=\textwidth]{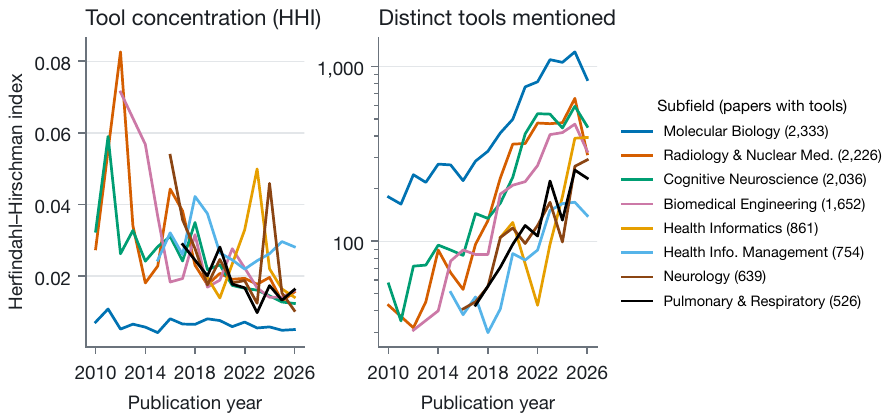}
\caption{Tool concentration by subfield and year for the eight largest subfields
(cells under 40 tool mentions suppressed). Left: Herfindahl--Hirschman index.
Right: distinct tools mentioned (log scale). Tool names are matched
case-insensitively here rather than through the pipeline's canonicaliser;
absolute levels differ from the analysis of record, the trend does not.}
\label{fig:concentration}
\end{figure}

Per-subfield methodological concentration was computed from the Tier-2 tool
extractions as the Herfindahl--Hirschman index and top-five share over
subfield~$\times$~year cells. Concentration falls as subfields mature: the
mention-weighted index across 846 cells averages $0.050$ under the
design-reweighted estimator ($0.025$ unweighted; mean top-five share $0.29$ and
$0.23$), and in Biomedical Engineering falls from $0.163$ in 2010 to $0.011$ by
2026 in the analysis of record, while distinct tool counts grow steadily
(Figure~\ref{fig:concentration}; the figure's independent canonicalisation puts
absolute levels lower and suppresses sparse early cells, so those two values are
not readable off it). The hypothesis that methodological tooling converges and
propagates shared mistakes is not supported. The associated interaction estimate
(any-flag on concentration, OR $1.38$ $[1.15, 1.66]$) is exploratory only: its outcome is a composite over unequal
exposure, computed across the full cohort rather than within ML, and expressed
per unit of an index whose observed mean is $0.067$ --- far below the range the
estimate extrapolates over.

\section{Full limitations}
\label{app:limits}

\paragraph{Taxonomy coverage.} The scan operationalizes five checks from a
single taxonomy \citep{kapoor2023leakage} and reports each as a separate rate.
Failure modes catalogued elsewhere --- full-dataset preprocessing,
hyperparameter leakage across folds, temporal and distributional shift, batch
and site confounding \citep{lones2024avoid,whalen2022navigating} --- are not
covered at cohort scale, though the first and third are recorded by the forensic
read at $n = 200$. The scan does not speak to questionable research practices in
the broader sense (selective reporting, undisclosed multiplicity); that
component of the original analysis plan was not built, and is reported as unbuilt
rather than as null. A paper passing all five checks has avoided five specific
failure modes, not been certified sound. Extending the taxonomy and adding a QRP
pass is the most direct future work this study motivates --- and the
availability funnel now quantifies, rather than assumes, the central obstacle to
doing so.

\paragraph{Subset coverage.} The extraction-plus-rule checks ran over a
$1{,}700$-paper subset, with applicability gating reducing analysable
denominators to a few hundred; their null subtype results should be read as
underpowered.

\paragraph{Construct validity of the checks.} All five checks presuppose a
predictive design and offer no \texttt{NOT\_APPLICABLE} verdict. The expectation
that non-predictive papers fall to \texttt{UNCLEAR} holds only partially; a
substantial share of non-ML papers received definite verdicts, most visibly on
the held-out-test-set check, which fires more often on non-ML than ML papers. We
therefore report no cross-arm failure contrasts, restrict failure rates to the ML corpus,
and leave the held-out check's subtype difference uninterpreted, since
ML-supported papers sit between ML-primary and non-ML papers in how central
their predictive claims are. Adding an applicability verdict and re-running the
affected checks is the cheapest correction available to a future version.

\paragraph{Classifier validation is based on a single rater.} The 60-paper blind
check was completed by one rater, so no human--human agreement figure is
available and the ceiling on achievable classifier accuracy is unknown. The
sample is small ($n = 60$) and the resulting confidence intervals are
correspondingly wide, spanning roughly 20 percentage points; the two
interpretations reported in Section~\ref{sec:instrument} have substantially
overlapping intervals and should not be read as distinguishable. Accuracy in the
two oversampled disagreement strata was $20\%$, and because those strata carry
low weight, the headline figure is driven mainly by the 30 all-agree papers.

\paragraph{The ML/non-ML definition was underspecified for review articles.} The
classification rule stated that merely citing or discussing machine-learning
work does not constitute machine-learning use, but did not address review and
survey articles explicitly. In the blind check the rater classified reviews by
subject matter --- treating reviews \emph{about} machine learning as
\texttt{ml} and reviews on other topics as \texttt{non\_ml} --- while the
cascade applied the method-use rule. Review, essay, and non-article items
account for 15 of the 28 rater--classifier disagreements. Both figures in
Section~\ref{sec:instrument} are reported for this reason. The corpus itself was
not filtered to exclude reviews: the sampling frame required
\texttt{type:article}, which in OpenAlex does not separate review articles from
primary research, and no document-language filter was applied, so a small number
of non-English items are present. Prevalence estimates should be read as
applying to the corpus as sampled, which includes review articles.

\paragraph{The classifier.} Every label is produced by proprietary hosted
models. Classification is a single-family confidence-gated cascade --- a weaker
independence guarantee than a two-family agreement gate, since correlated
failure within a family is more plausible; the extraction checks' two passes are
likewise tiers of one family and are a stability check, not replication.
Validity rests on the blind human spot-check reported in
Section~\ref{sec:instrument}, with cross-family stability at $\kappa \approx
0.87$ (stage 1) and $\approx 0.5$ (stage 2). Ambiguity is routed conservatively
(\texttt{UNCLEAR}, not \texttt{FAIL}; not-run recorded as not-applicable).
Because an \texttt{UNCLEAR} verdict removes a paper from the denominator as well
as the numerator, this makes the count of detected failures a floor rather than
the rate itself: a failure described in hedged or unconventional language is
more likely to be dropped as untested than miscounted as a pass. Model behaviour
is a moving target: results reflect the specific snapshots enumerated in
Appendix~\ref{app:class} and carry no multi-seed stability estimate for
single-pass stages.

\paragraph{A citation-based moderator was pre-specified but not evaluated.} The
analysis plan included \texttt{cites\_key\_methodological\_refs} --- whether a
paper cites key methodological or reporting-standards references --- as a
candidate moderator. It was not evaluated. The reference set was never
operationalised: which works should count as ``key methodological references''
across many biomedical subfields was not resolved, and the configuration was
left empty rather than populated with an arbitrary list, with the field held at
\texttt{None} rather than defaulting to \texttt{False}, so no reported result
treats ``unconfigured'' as ``does not cite''. A post-hoc check indicates the
moderator would also have been underpowered. Reference lists are available via
OpenAlex for approximately $82\%$ of cohort papers (median 39 references per
paper), but citation to any individual candidate reference is rare within this
corpus: of $49{,}179$ papers, 11 cite \citet{kapoor2023leakage} and 21 cite the
CONSORT-AI reporting guidelines, with pooling across plausible candidates
yielding on the order of 40 exposed papers. Any future attempt would
additionally face non-random missingness in reference availability, which tracks
publisher deposit practice and conflates ``did not cite'' with ``no reference
data'', and the fact that citing a methodological reference is not evidence of
adherence to it.

\paragraph{Cohort attrition.} Only papers with a retrievable OA PDF and
successful extraction enter analysis ($27{,}200$ of ${\sim}49{,}000$ sampled);
exclusions are recorded, not imputed. Truncation by host rate-limiting is
non-random, but round-robin ordering preserves stratum balance, so the effect is
wider intervals rather than differential composition. OA availability is not
independent of venue or era --- outcomes this study analyses --- so results
generalize to fetchable OA biomedical literature. Cohort membership inherits
OpenAlex's subfield assignments and their errors. The analysis of record
contains ${\sim}1.7\%$ duplicated rows ($2.6\%$ of ML vs.\ $1.2\%$ of non-ML
papers, since repaired); identical verdicts leave within-group rates unaffected
while inflating the ML arm's row count, so row-level analyses slightly overstate
precision.

\paragraph{The audit.} The no-rescue standard makes the funnel a lower bound on
what released artefacts could yield under effort (an explicit extrapolation is
reported); conversely, the L2$+$ readers deep-audit only GitHub claims in
canonical \texttt{owner/repo} form (59 of 640 surviving links), so measured
survival below L1 is specific to that subset. Host class for dead links is
recovered from reason codes rather than recorded URLs, and archival mortality is
consequently bounded, not measured (Appendix~\ref{app:audit}). Extending the
readers to archival hosts is the highest-value extension.

\paragraph{Claim inflation is claims-based.} The forensic read records what
papers report; the true tax --- reported minus faithful rerun --- requires
re-execution at a scale this study does not reach. Because the screening flags
and the forensic leakage construct do not coincide, contrasts against screening
flags are rigor-flag contrasts, not measured leakage taxes. The corpus-wide
meta-analytic version is further limited by shallow-extractor yield ($n = 86$).

\paragraph{Measures and design.} Venue quality uses OpenAlex two-year mean
citedness --- an open JIF analogue, not field-normalized; venues without summary
statistics are excluded pairwise. The comparisons are observational:
frequency-matched at design, regression-adjusted at analysis, neither
individually matched nor randomized; residual confounding cannot be ruled out.
Test-set adequacy marks under-reporting as not-assessable rather than negative;
to the extent under-reporting correlates with rigor, prevalence is understated.


\begin{thebibliography}{99}
\bibitem[Benjamini \& Hochberg(1995)]{benjamini1995controlling}
Benjamini, Y. and Hochberg, Y. (1995). Controlling the false discovery rate: a
practical and powerful approach to multiple testing. \emph{Journal of the Royal
Statistical Society: Series B}, 57(1):289--300.
\bibitem[Bland \& Altman(1986)]{blandaltman1986}
Bland, J.~M. and Altman, D.~G. (1986). Statistical methods for assessing
agreement between two methods of clinical measurement. \emph{The Lancet},
327(8476):307--310.
\bibitem[Brier(1950)]{brier1950verification}
Brier, G.~W. (1950). Verification of forecasts expressed in terms of
probability. \emph{Monthly Weather Review}, 78(1):1--3.
\bibitem[Cohen(1960)]{cohen1960kappa}
Cohen, J. (1960). A coefficient of agreement for nominal scales.
\emph{Educational and Psychological Measurement}, 20(1):37--46.
\bibitem[Collins et al.(2021)]{collins2021tripodai}
Collins, G.~S., Dhiman, P., Andaur Navarro, C.~L., Ma, J., Hooft, L., Reitsma,
J.~B., Logullo, P., Beam, A.~L., Peng, L., Van Calster, B., van Smeden, M.,
Riley, R.~D., and Moons, K.~G.~M. (2021). Protocol for development of a
reporting guideline (TRIPOD-AI) and risk of bias tool (PROBAST-AI) for
diagnostic and prognostic prediction model studies based on artificial
intelligence. \emph{BMJ Open}, 11(7):e048008.
\bibitem[Hanley \& McNeil(1982)]{hanley1982meaning}
Hanley, J.~A. and McNeil, B.~J. (1982). The meaning and use of the area under a
receiver operating characteristic (ROC) curve. \emph{Radiology},
143(1):29--36.
\bibitem[Harris et al.(2020)]{harris2020array}
Harris, C.~R. et al. (2020). Array programming with NumPy. \emph{Nature},
585:357--362.
\bibitem[Kapoor \& Narayanan(2023)]{kapoor2023leakage}
Kapoor, S. and Narayanan, A. (2023). Leakage and the reproducibility crisis in
machine-learning-based science. \emph{Patterns}, 4(9):100804.
\bibitem[Kerby(2014)]{kerby2014simple}
Kerby, D.~S. (2014). The simple difference formula: an approach to teaching
nonparametric correlation. \emph{Comprehensive Psychology}, 3:11.IT.3.1.
\bibitem[Khraisha et al.(2024)]{khraisha2024can}
Khraisha, Q., Put, S., Kappenberg, J., Warraitch, A., and Hadfield, K. (2024).
Can large language models replace humans in systematic reviews? Evaluating
GPT-4's efficacy in screening and extracting data from peer-reviewed and grey
literature in multiple languages. \emph{Research Synthesis Methods},
15(4). \url{https://doi.org/10.1002/jrsm.1715}
\bibitem[Landis \& Koch(1977)]{landis1977measurement}
Landis, J.~R. and Koch, G.~G. (1977). The measurement of observer agreement for
categorical data. \emph{Biometrics}, 33(1):159--174.
\bibitem[Lones(2024)]{lones2024avoid}
Lones, M.~A. (2024). How to avoid machine learning pitfalls: a guide for
academic researchers. \emph{arXiv preprint arXiv:2108.02497v5} (originally
posted 2021; revised August 2024).
\bibitem[Mann \& Whitney(1947)]{mann1947test}
Mann, H.~B. and Whitney, D.~R. (1947). On a test of whether one of two random
variables is stochastically larger than the other. \emph{The Annals of
Mathematical Statistics}, 18(1):50--60.
\bibitem[McKinney(2010)]{mckinney2010data}
McKinney, W. (2010). Data structures for statistical computing in Python. In
\emph{Proceedings of the 9th Python in Science Conference}, pages 56--61.
\bibitem[Norgeot et al.(2020)]{norgeot2020miclaim}
Norgeot, B., Quer, G., Beaulieu-Jones, B.~K., Torkamani, A., Dias, R.,
Gianfrancesco, M., Arnaout, R., Kohane, I.~S., Saria, S., Topol, E.,
Obermeyer, Z., Yu, B., and Butte, A.~J. (2020). Minimum information about
clinical artificial intelligence modeling: the MI-CLAIM checklist. \emph{Nature
Medicine}, 26(9):1320--1324.
\bibitem[Priem et al.(2022)]{priem2022openalex}
Priem, J., Piwowar, H., and Orr, R. (2022). OpenAlex: A fully-open index of
scholarly works, authors, venues, institutions, and concepts.
\emph{arXiv:2205.01833}.
\bibitem[Roberts et al.(2021)]{roberts2021common}
Roberts, M., Driggs, D., Thorpe, M., Gilbey, J., Yeung, M., Ursprung, S.,
Aviles-Rivero, A.~I., Etmann, C., McCague, C., Beer, L., Weir-McCall, J.~R.,
Teng, Z., Gkrania-Klotsas, E., AIX-COVNET, Rudd, J.~H.~F., Sala, E., and
Sch\"onlieb, C.-B. (2021). Common pitfalls and recommendations for using
machine learning to detect and prognosticate for COVID-19 using chest
radiographs and CT scans. \emph{Nature Machine Intelligence}, 3:199--217.
\bibitem[Seabold \& Perktold(2010)]{seabold2010statsmodels}
Seabold, S. and Perktold, J. (2010). statsmodels: Econometric and statistical
modeling with Python. In \emph{Proceedings of the 9th Python in Science
Conference}, pages 92--96.
\bibitem[Vabalas et al.(2019)]{vabalas2019machine}
Vabalas, A., Gowen, E., Poliakoff, E., and Casson, A.~J. (2019). Machine
learning algorithm validation with a limited sample size. \emph{PLOS ONE},
14(11):e0224365.
\bibitem[Virtanen et al.(2020)]{virtanen2020scipy}
Virtanen, P. et al. (2020). SciPy 1.0: fundamental algorithms for scientific
computing in Python. \emph{Nature Methods}, 17:261--272.
\bibitem[Whalen et al.(2022)]{whalen2022navigating}
Whalen, S., Schreiber, J., Noble, W.~S., and Pollard, K.~S. (2022). Navigating
the pitfalls of applying machine learning in genomics. \emph{Nature Reviews
Genetics}, 23(3):169--181.
\bibitem[Wilson(1927)]{wilson1927probable}
Wilson, E.~B. (1927). Probable inference, the law of succession, and statistical
inference. \emph{Journal of the American Statistical Association},
22(158):209--212.
\bibitem[Wynants et al.(2020)]{wynants2020prediction}
Wynants, L., Van Calster, B., Collins, G.~S., Riley, R.~D., Heinze, G., Schuit,
E., Bonten, M.~M.~J., Dahly, D.~L., Damen, J.~A., Debray, T.~P.~A., et al.
(2020). Prediction models for diagnosis and prognosis of covid-19: systematic
review and critical appraisal. \emph{BMJ}, 369:m1328.
\end{thebibliography}
\end{document}